%% file: main.tex
\documentclass[review=false,anonymous=false,nonacm]{acmart}

\AtBeginDocument{%
  \providecommand\BibTeX{{%
    \normalfont B\kern-0.5em{\scshape i\kern-0.25em b}\kern-0.8em\TeX}}}

\setcopyright{acmcopyright}
\copyrightyear{2018}
\acmYear{2018}
\acmDOI{10.1145/1122445.1122456}

\usepackage{booktabs} 
\usepackage{url}

\usepackage{caption}
\usepackage[all]{nowidow}
\usepackage{wrapfig}
\usepackage{array}
\usepackage{arydshln}
\usepackage{tabularx}
\usepackage{multirow}
\usepackage{arydshln}
\newcolumntype{L}[1]{>{\raggedright\let\newline\\\arraybackslash\hspace{0pt}}m{#1}}
\newcolumntype{C}[1]{>{\centering\let\newline\\\arraybackslash\hspace{0pt}}m{#1}}
\newcolumntype{R}[1]{>{\raggedleft\let\newline\\\arraybackslash\hspace{0pt}}m{#1}}

\usepackage{wrapfig,lipsum,booktabs} 

\def\authnotes{1}
\newcounter{notectr}[section]
\newcommand{\thenote}{\thesubsection.\arabic{notectr}\refstepcounter{notectr}}

\newcommand{\note}[2]{$\ll$#1~\thenote: #2$\gg$}
\newcommand{\cnote}[1]{\ifnum\authnotes=1 \textcolor{blue}{\note{Comment:}{#1}}\fi}

\copyrightyear{2026}
\acmYear{2026}
\setcopyright{acmlicensed}\acmConference[CHI '26]{CHI}{Nov 5-9, 2026}{USA}
\acmBooktitle{CHI'24, Nov, 2026, USA}
\acmPrice{15.00}
\acmDOI{10.1145/3491102.43}
\acmISBN{978-1-4503-9157-3/22/04}

\author{ATM Mizanur Rahman}
\affiliation{
  \department{Computer Science}
  \institution{University of Illinois Urbana-Champaign}
  \city{Champaign}
  \state{Illinois}
  \country{USA}}
\email{amr12@illinois.edu}

\author{Syed Ishtiaque Ahmed}
\affiliation{
  \department{Computer Science}
  \institution{University of Toronto}
  \city{Toronto}
  \state{Ontario}
  \country{Canada}}
\email{ishtiaque@cs.toronto.edu}

\author{Sharifa Sultana}
\affiliation{
  \department{Computer Science}
  \institution{University of Illinois Urbana-Champaign}
  \city{Champaign}
  \state{Illinois}
  \country{USA}}
\email{sharifas@illinois.edu}

\begin{document}



\title[Living Beneath the Cloud]{Living Beneath the Cloud: Community Accountability and Political Transitions Around a State-Owned Data Center in Bangladesh}


\begin{abstract}

Governments promote data centers as a means of national development, yet their construction and operation can reshape the livelihoods and environments of local communities. Understanding such development requires examining whether its promises translate into improvements in residents' lives and who remains accountable to these communities when governments change. To examine this, we conducted a four-month ethnographic study of the state-owned National Data Center in Kaliakoir, Bangladesh. We found that promises of jobs and better living conditions encouraged residents to give up their land. As development progressed, residents described lost livelihoods, temporary employment, rising living costs, loss of green spaces, and difficulties accessing water and electricity. Although two political transitions changed development narratives and priorities, residents' concerns remained unresolved. Drawing on these findings and the Local-Impact Audit Framework, we propose a \textit{Community-Accountable Infrastructure Lifecycle Framework} to support community participation, protect local livelihoods and resources, and maintain institutional accountability throughout infrastructure development and across political transitions.

\end{abstract}



\settopmatter{printfolios=true}

\maketitle

\input{1.intro.tex}
\input{2.lit.tex}
\input{3.methods.tex}
\input{5.find.tex} 
\input{6.discussion.tex}

\input{6.lim-fw-con.tex}



\bibliographystyle{ACM-Reference-Format}
\bibliography{sample-base}

\end{document}

%% file: 1.intro.tex
\section{Introduction}

Data centers support a wide range of digital technologies, including cloud computing, online services, artificial intelligence, and government information systems \cite{IEA2025EnergyAI,OECD2026DigitalGovernmentOutlook,Barroso2019Datacenter}. Although digital services often operate in the cloud, data centers depend on physical resources such as land, electricity, and water \cite{EdwardsCooperHogan2025CriticalDataCenterStudies,Hogan2015DataFlowsWaterWoes,UNCTAD2024DigitalEconomy,ShehabiEtAl2024DataCenterEnergy,Monserrate2022CloudMaterial}. Their construction and operation can therefore affect the local environments and communities that support them \cite{EdwardsCooperHogan2025CriticalDataCenterStudies,Hogan2015DataFlowsWaterWoes,Mytton2021DataCentreWaterConsumption}. Around the globe, governments promote data centers as investments that can strengthen technological capacity, create employment, and support economic growth \cite{Ireland2026DataCentreEconomicValue,UK2026DataCentreCovenant,Vonderau2019ScalingCloud,KailashLin2026LocalizedImaginaries}. Similarly, in Bangladesh, the Awami League government promoted digital infrastructure as a means of national development through its \emph{Digital Bangladesh} initiative \cite{Aziz2021DigitalPitfalls,IslamGronlund2011DigitalBangladesh}. As part of this initiative, the government developed the National Data Center within Kaliakoir Hi-Tech Park in Gazipur, operated by the state-owned Bangladesh Data Center Company Limited (BDCCL). However, the facility was developed in an area where local communities had long depended on land and water for farming, fishing, and other livelihood activities.

Previous research in human-computer interaction (HCI), computer-supported cooperative work (CSCW), and science and technology studies (STS) has examined how infrastructure carries political meanings and how shared visions of technological progress can shape development decisions \cite{Larkin2013PoliticsPoetics,JasanoffKim2015Dreamscapes,JasanoffKim2009ContainingAtom}. Studies of data centers in Sweden and Singapore have examined how these facilities become part of broader regional and national development visions \cite{Vonderau2019ScalingCloud,KailashLin2026LocalizedImaginaries}. Recent research has also drawn attention to the local socioeconomic and environmental dimensions of data center development \cite{NgataEtAl2025CloudNextDoor,KanjilalSinghDangwal2026JustAIJustLand,SovacoolEtAl2022NordicDatacenters,Rone2024ShapeCloud,JLARC2024DataCentersVirginia}. More recently, the \emph{Local-Impact Audit Framework} was proposed to assess the environmental consequences of data centers through recurring audits and independent verification \cite{SultanaAhmed2026BeyondPUE}.

However, how governments respond to the local consequences of data center development over time remains an important question, particularly when political leadership changes. A new government may change its development priorities or question earlier decisions. Yet the data center continues to operate, and local communities continue to live with the consequences of its development. This raises questions about who remains responsible for fulfilling earlier development promises and addressing community concerns. To investigate these questions, we conducted a four-month ethnographic study of the BDCCL National Data Center and its surrounding communities in Kaliakoir, Bangladesh. We conducted semi-structured interviews with 54 participants, including local residents, former farmers and fishers, business owners, data center workers and managers, hospital staff, and people connected to local government.  Participants' accounts covered several years, from earlier agricultural activities and infrastructure construction to the data center's operation and subsequent political changes. Our research questions were:

\textbf{RQ1:} How have local livelihoods and everyday life changed during the development of the BDCCL National Data Center, and how do residents' experiences relate to earlier development promises?

\textbf{RQ2:} How do local residents experience and interpret changes in their environment and access to essential resources around the BDCCL National Data Center?

\textbf{RQ3:} How have political narratives and development priorities surrounding the BDCCL National Data Center changed across political transitions, and what do these changes reveal about long-term accountability to affected communities?

We found that promises of employment and local development encouraged some residents to accept the data center project, while others feared that opposing it would be seen as opposing the government. As development progressed, residents experienced the loss of agricultural livelihoods, changes in local businesses, and rising living costs. Many of the jobs available to local residents were temporary. Most technical jobs required skills that local residents did not have. Alongside these economic changes, residents reported the loss of green spaces, difficulties accessing groundwater, and electricity disruptions. These problems remained even after two political transitions. The interim government raised allegations of corruption and poor management in earlier ICT development initiatives. Political changes also led to the cancellation of earlier agreements with foreign companies and efforts to establish new contracts. Despite these changes, residents reported that their problems remained unresolved.

We make three contributions to HCI and CSCW research. \textbf{First}, we provide an ethnographic account of how the development of a state-owned data center affects local livelihoods, living conditions, and access to essential resources. \textbf{Second}, we extend research on the politics of infrastructure by connecting development promises, community experiences, and long-term accountability across political transitions. \textbf{Third}, drawing on our findings and the Local-Impact Audit Framework \cite{SultanaAhmed2026BeyondPUE}, we propose a \emph{Community-Accountable Infrastructure Lifecycle Framework} that outlines principles for ensuring accountability toward local communities throughout the planning, development, and operation of digital infrastructure.

%% file: 2.lit.tex
\section{Related Work}

\subsection{Digital Infrastructure, Local Livelihoods, and Environmental Consequences}

Data centers depend on physical resources such as land, electricity, and water, connecting them to local environments and communities \cite{EdwardsCooperHogan2025CriticalDataCenterStudies,Hogan2015DataFlowsWaterWoes,Brodie2020ClimateExtraction,UNCTAD2024DigitalEconomy,GuttaEtAl2026InfrastructureSiting,Pickren2018GlobalAssemblage,Monserrate2022CloudMaterial}. Previous studies have examined the electricity use and carbon emissions of data centers and AI systems \cite{Masanet2020Recalibrating,ShehabiEtAl2024DataCenterEnergy,Strubell2019Energy,deVries2023GrowingEnergy}. Environmental assessments that focus primarily on energy efficiency and carbon emissions can overlook other impacts related to construction, equipment production, water consumption, and waste \cite{WhiteheadEtAl2014DataCentresPart1,WhiteheadEtAl2015DataCentresPart2,RosaEtAl2026EnvironmentalHPC,GuptaEtAl2021ChasingCarbon,UctugUnver2023DataCenterLCA,Luccioni2023BLOOM}. Moreover, growing demand for computing can generate additional waste and offset improvements in efficiency \cite{LordEtAl2025WorldNotEnough,LuccioniStrubellCrawford2025JevonsParadox,WangEtAl2024AIWaste,FreitagEtAl2021ICTClimate,Widdicks2023SystemsThinking}. Beyond these environmental concerns, data center development can reshape local livelihoods and economies \cite{NgataEtAl2025CloudNextDoor,Rone2024ShapeCloud,SovacoolEtAl2022NordicDatacenters}. Studies of data centers in Northern Virginia and Telangana have identified concerns around land acquisition, employment, and the distribution of economic benefits \cite{NgataEtAl2025CloudNextDoor,KanjilalSinghDangwal2026JustAIJustLand,JLARC2024DataCentersVirginia}. Research in Bangladesh has similarly connected land acquisition and infrastructure development to displacement, unequal power relationships, and changing political priorities \cite{Adnan2013LandGrabsBangladesh,Mondal2023LandExpropriation,AhmedMimJackson2015ResidualMobilities,FeldmanGeisler2012LandExpropriation}.

Data center development can also affect the environmental resources that support everyday life \cite{UNCTAD2024DigitalEconomy,Next102026DataCenterWaterJustice}. Data centers require electricity and can consume water both for cooling and through electricity generation \cite{Mytton2021DataCentreWaterConsumption,SiddikShehabiMarston2021EnvironmentalFootprint,ShehabiEtAl2024DataCenterEnergy,KarimiEtAl2022WaterEnergyTradeoffs,Ristic2015WaterFootprint}. These resource demands vary depending on location, cooling technology, electricity sources, and computing workloads \cite{LiYangIslamRen2025MakingAILessThirsty,XiaoEtAl2025NetZeroAIServers,SiddikShehabiMarston2021EnvironmentalFootprint,LeiMasanet2022ClimatePUEWUE,LeiEtAl2025WorkloadWater}. Some data centers are also located in regions that already experience water stress \cite{RosaEtAl2026WaterStressedDataCenters}. Other concerns include electricity supply, noise, air pollution, and potential health risks \cite{NgataEtAl2025CloudNextDoor,Young2026CloudsHorizon,HanEtAl2024UnpaidToll,JLARC2024DataCentersVirginia,ChenEtAl2026DataCenterAirQuality}. However, technical measurements alone cannot fully capture what environmental changes mean to communities, particularly when resources such as water are central to their everyday lives and relationships with the environment \cite{PasekVaughanStarosielski2023WorldWideWebCarbon,Lehuede2025ElementalEthics,Corburn2005StreetScience}. Environmental justice research emphasizes the importance of examining who benefits from development, who experiences its costs, and whose needs receive recognition \cite{Schlosberg2007DefiningEnvironmentalJustice,Schlosberg2004ReconceivingJustice,JenkinsEtAl2016EnergyJustice,Walker2012EnvironmentalJustice}. Studies of data centers show that communities may welcome economic opportunities and infrastructure improvements while raising concerns about land loss, environmental changes, and access to essential resources \cite{NgataEtAl2025CloudNextDoor,KanjilalSinghDangwal2026JustAIJustLand,WoluchemEtAl2026AIFactoryPennsylvania,SovacoolEtAl2022NordicDatacenters,Rone2024ShapeCloud,MurphyBrodie2026CanaryDataMine}. 

Prior work has examined the socioeconomic and environmental consequences of company-owned data centers \cite{NgataEtAl2025CloudNextDoor,KanjilalSinghDangwal2026JustAIJustLand,WoluchemEtAl2026AIFactoryPennsylvania,Rone2024ShapeCloud}. However, less is understood about how changes in local livelihoods and living conditions unfold over time around state-owned data centers in relation to earlier government development promises. Understanding environmental consequences also requires examining how residents experience changes in their access to essential resources, particularly when facility-level environmental data are limited \cite{Mytton2021DataCentreWaterConsumption,Next102026DataCenterWaterJustice}. These gaps motivate our first two research questions. \textbf{RQ1:} How have local livelihoods and everyday life changed during the development of the BDCCL National Data Center, and how do residents' experiences relate to earlier development promises? \textbf{RQ2:} How do local residents experience and interpret changes in their environment and access to essential resources around the BDCCL National Data Center?

\subsection{The Politics and Poetics of Digital Infrastructure}

Infrastructure is embedded in the social practices and relationships through which people use it \cite{StarRuhleder1996EcologyInfrastructure,Star1999EthnographyInfrastructure, rahman2026repair}. Beyond its material and technical functions, infrastructure also carries political meanings and promises of progress, modernity, and development that shape relationships among governments, institutions, and communities \cite{Larkin2013PoliticsPoetics,HarveyKnox2012EnchantmentsInfrastructure,AppelAnandGupta2018IntroductionPromise,MartinKailashLin2026WorkInfrastructure,Winner1980ArtifactsPolitics}. The concept of \emph{sociotechnical imaginaries} explains how shared visions of technological progress shape national identity, political priorities, and development decisions \cite{JasanoffKim2015Dreamscapes,JasanoffKim2009ContainingAtom,MagerKatzenbach2021FutureImaginaries}. Studies of data centers in Sweden, Ireland, and Singapore illustrate how these facilities become part of broader visions of regional development, technological innovation, and economic competitiveness \cite{Vonderau2019ScalingCloud,KailashLin2026LocalizedImaginaries,BresnihanBrodie2021Extractive,MurphyBrodie2026CanaryDataMine}. 
However, such development visions can reinforce existing inequalities and raise concerns about unequal power and participation \cite{Datta2018DigitalTurn,Johnson2019InBetweens}.

These development visions can also shape whose interests receive attention and how communities respond to infrastructure decisions. Presenting political and social problems as technical matters can draw attention away from unequal power relationships \cite{Li2007WillImprove,Scott1998SeeingLikeState}. Research on India's Smart Cities program and Aadhaar illustrates how digital development can reshape citizenship while creating inequalities in participation and access to public benefits \cite{Datta2018DigitalTurn,SinghJackson2021SeeingInfrastructure}. In Bangladesh, infrastructure and digital development initiatives have been closely connected to political leadership and national progress \cite{Chowdhury2026MobsMegaprojects,Aziz2021DigitalPitfalls,IslamGronlund2011DigitalBangladesh}. They have also raised concerns about political control and differences between government priorities and local needs \cite{Aziz2021DigitalPitfalls,SahaEtAl2022SustainableICTD}. Similar tensions arise in data center development, where public support depends on economic and environmental concerns as well as who controls the infrastructure \cite{HeeringVoeten2026PublicSupport,SovacoolEtAl2022NordicDatacenters,Rone2024ShapeCloud,MurphyBrodie2026CanaryDataMine}. The promises surrounding infrastructure can also change over time. Infrastructure projects can fail to deliver the futures they promise \cite{Burrell2020HalfBuiltAssemblages,CarseKneas2019UnbuiltUnfinished,Williams2017UnfinishedProjects}. Studies of an abandoned data center in Canada show how infrastructure can remain physically present even after its operations end \cite{Velkova2019ImpermanentInfrastructures,BrodieVelkova2021CloudRuins}. Research on water infrastructure in Vietnam and South Africa further illustrates how political and institutional changes can reshape responsibilities for existing infrastructure \cite{Schwenkel2015SpectacularInfrastructure,vonSchnitzler2016DemocracyInfrastructure}.

Prior work has examined development expectations and the consequences of closure in company-owned data centers, as well as changing institutional responsibilities \cite{Burrell2020HalfBuiltAssemblages,Velkova2019ImpermanentInfrastructures,BrodieVelkova2021CloudRuins,Schwenkel2015SpectacularInfrastructure,vonSchnitzler2016DemocracyInfrastructure}. However, less is known about how political transitions reshape the narratives and development priorities of state-owned data centers that remain operational. This is particularly important in contexts like Bangladesh, where infrastructure development is closely tied to political leadership \cite{Chowdhury2026MobsMegaprojects,Aziz2021DigitalPitfalls,IslamGronlund2011DigitalBangladesh}. This gap motivates our third research question. \textbf{RQ3:} How have political narratives and development priorities surrounding the BDCCL National Data Center changed across political transitions, and what do these changes reveal about long-term accountability to affected communities?

\subsection{Community Participation and Accountability Across the Infrastructure Lifecycle}

Research in HCI, CSCW, and participatory design has emphasized the importance of involving affected communities in infrastructure development \cite{LeDantecDiSalvo2013InfrastructuringPublics,Karasti2014InfrastructuringPD,CostanzaChock2020DesignJustice}. The concept of \emph{infrastructuring} emphasizes building relationships and supporting participation as community needs change over time \cite{LeDantecDiSalvo2013InfrastructuringPublics,Karasti2014InfrastructuringPD}. Meaningful participation requires  opportunities for communities to influence decisions that affect their lives \cite{CostanzaChock2020DesignJustice,SahaEtAl2024HearingCommunityVoices,SloaneEtAl2022ParticipationDesignFix,Birhane2022PowerPeople,Harrington2019Deconstructing}. This also requires recognizing unequal power relationships and allowing communities to express disagreement and challenge decisions \cite{Arnstein1969LadderCitizenParticipation,BjorgvinssonEhnHillgren2012AgonisticPD,DelgadoYangMadaioYang2023ParticipatoryTurn,DiSalvo2012AdversarialDesign}. Research in Bangladesh has highlighted the need for stronger connections between digital development decision-makers and local communities \cite{SahaEtAl2022SustainableICTD}. Studies of data center development in India and the United States have also identified limited community involvement, competing interests, and challenges related to transparency and local oversight \cite{KanjilalSinghDangwal2026JustAIJustLand,NgataEtAl2025CloudNextDoor,Young2026CloudsHorizon,JLARC2024DataCentersVirginia}.

Community participation alone does not establish who is responsible for addressing the consequences of infrastructure development. Accountability requires decision-makers to explain and justify their actions to a body that can question their decisions and impose consequences \cite{Bovens2007AnalysingAssessingAccountability,Wieringa2020WhatToAccountFor}. Identifying responsibility can be difficult when multiple institutions have different levels of authority \cite{LeDantecEdwards2010AcrossBoundaries,CooperMossLauferNissenbaum2022AlgorithmicSociety,Thompson1980ManyHands, rahman2026patching}. Research on impact assessments emphasizes the importance of recognizing the harms communities experience, involving affected communities, and monitoring impacts throughout a project's life \cite{MetcalfEtAl2021AlgorithmicImpactAssessments,OFaircheallaigh2007EnvironmentalAgreements,MorrisonSaundersEtAl2024ImpactAssessmentFollowUp,OFaircheallaigh2010PublicParticipation,Moss2021AssemblingAccountability}. In data center research, the \emph{Local-Impact Audit Framework} proposes recurring assessments and independent verification of environmental performance, water stewardship, regulatory compliance, and local disclosure \cite{SultanaAhmed2026BeyondPUE}. However, limited access to facility-level water consumption data can make such assessments difficult \cite{Mytton2021DataCentreWaterConsumption,Next102026DataCenterWaterJustice}.

Maintaining accountability over time is particularly challenging when institutional priorities and political leadership change. Research on long-term digital infrastructure has identified tensions between current institutional priorities and future commitments \cite{RibesFinholt2009LongNow,KarastiBakerMillerand2010InfrastructureTime,SteinhardtJackson2015AnticipationWork}. Political transitions can also affect development priorities, the completion of public projects, and the delivery of public services \cite{Mondal2023LandExpropriation,ThomasDarsey2024ElectoralCyclesPublicWorks,AkhtariMoreiraTrucco2022PoliticalTurnover}. Yet infrastructure and its consequences for local communities can remain long after the political arrangements surrounding its development have changed \cite{Schwenkel2015SpectacularInfrastructure,vonSchnitzler2016DemocracyInfrastructure}.

Prior work has examined community participation and impact assessment in infrastructure development, as well as how political transitions affect public projects and service delivery \cite{ThomasDarsey2024ElectoralCyclesPublicWorks,AkhtariMoreiraTrucco2022PoliticalTurnover}. However, less is understood about how earlier development commitments and responsibilities toward affected communities are maintained across political transitions when state-owned data centers remain operational. This gap further motivates RQ3, particularly its focus on long-term accountability to affected communities across political transitions. Drawing on our findings and the \emph{Local-Impact Audit Framework}, we propose a \emph{Community-Accountable Infrastructure Lifecycle Framework} that connects community participation, impact monitoring, and institutional responsibility throughout the infrastructure lifecycle.

%% file: 3.methods.tex
\begin{table}[t]
\centering
\renewcommand{\arraystretch}{0.85}
\setlength{\tabcolsep}{4pt}

\begin{tabular}{|c|}
\hline

\multicolumn{1}{|c|}{\textbf{Total Participants:} 54 (Female: 15, Male: 39)}\\
\hdashline

\multicolumn{1}{|c|}{\textbf{Participant Roles}}\\
\hdashline
\multicolumn{1}{|c|}{
\begin{tabular}{r@{\hspace{8pt}}l}
Local Residents: & 27 (Female: 9, Male: 18)\\
Former Construction Workers: & 5 (Female: 0, Male: 5)\\
Local Business Owners: & 4 (Female: 0, Male: 4)\\
Data Center Personnel: & 9 (Female: 3, Male: 6)\\
Healthcare Personnel: & 4 (Female: 3, Male: 1)\\
Community Representatives and Experts: & 5 (Female: 0, Male: 5)
\end{tabular}
}\\
\hdashline

\multicolumn{1}{|c|}{\textbf{Age Range (in Years)}}\\
\hdashline
\multicolumn{1}{|c|}{
\begin{tabular}{r@{\hspace{8pt}}l}
All: & 24--61, Median: 37.5\\
Female: & 30--45, Median: 34\\
Male: & 24--61, Median: 38
\end{tabular}
}\\
\hdashline

\multicolumn{1}{|c|}{\textbf{Education}}\\
\hdashline
\multicolumn{1}{|c|}{
\begin{tabular}{r@{\hspace{8pt}}l}
Primary Education or Below: & 6 (Female: 0, Male: 6)\\
Secondary School Certificate (SSC): & 16 (Female: 6, Male: 10)\\
Higher Secondary Certificate (HSC): & 13 (Female: 5, Male: 8)\\
Bachelor's Degree: & 15 (Female: 4, Male: 11)\\
Master's Degree or Above: & 4 (Female: 0, Male: 4)
\end{tabular}
}\\
\hdashline

\multicolumn{1}{|c|}{\textbf{Years Living or Working in the Local Area}}\\
\hdashline
\multicolumn{1}{|c|}{
\begin{tabular}{r@{\hspace{8pt}}l}
Less than 5 years: & 2\\
5--10 years: & 10\\
11--20 years: & 8\\
21--30 years: & 13\\
More than 30 years: & 21
\end{tabular}
}\\

\hline
\end{tabular}

\caption{The demographic details of the participants}
\label{Tab:demo}
\end{table}

\section{Method}

We conducted a four-month long (May 2026 - Aug 2026) ethnographic study in Kaliakoir, Gazipur, Bangladesh, focusing on the National Data Center operated by Bangladesh Data Center Company Limited (BDCCL) and the communities living around it. We conducted field observations, semi-structured interviews with local residents, data center workers, managers, and other people connected to the area to understand local livelihoods and everyday life, environmental conditions and access to resources, and political narratives surrounding the data center. 

\subsection{Study Site and Context}

Our study focuses on communities surrounding the National Data Center in Kaliakoir, an area in Gazipur district located approximately 40 kilometers from the capital \cite{IIFCMahindraDevConsultants2010KaliakoirRAP}. The data center (Figure~\ref{fig:field}(a)) is located within Kaliakoir Hi-Tech Park, which was known as Bangabandhu Hi-Tech City during part of its development \cite{PPPAKaliakairHiTechCityProjectInfo}. Kaliakoir includes both rural and developing urban areas, with agricultural land, residential settlements, local markets, and industrial establishments. A 2010 assessment of the Hi-Tech Park identified several surrounding villages, including Janerchala, Pirer Teki, Naya Para, and Goalbathan \cite{IIFCMahindraDevConsultants2010KaliakoirRAP}. 

The development of the Hi-Tech Park began as a government initiative to attract technology industries and create employment opportunities \cite{PPPAKaliakairHiTechCityProjectInfo}. In 2015, the government approved the development of a Tier-IV National Data Center within the park \cite{DailyStar2015HiTechDataCentreGoAhead}. The facility was developed through the Bangladesh Computer Council (BCC) and inaugurated by Prime Minister Sheikh Hasina on November 28, 2019 \cite{DailyStar2019PMOpensNationalDataCentre}. In September 2020, the government established Bangladesh Data Center Company Limited (BDCCL), a state-owned company responsible for managing and operating the facility \cite{BDCCLCloudJointVentureTerms}. The data center provides data storage, cloud computing, and related digital infrastructure services for government institutions and other organizations.

The data center was developed as part of the broader \emph{Digital Bangladesh} initiative, which the Awami League introduced in 2008 to expand digital technologies, government services, and technological infrastructure across Bangladesh \cite{Chowdhury2021BangladeshDigitalJourney}. Its development and operation also span an important period of political change. The project was planned, developed, and inaugurated during the Awami League government's tenure under Prime Minister Sheikh Hasina. Following student-led protests, her government fell on August 5, 2024, and an interim government led by Muhammad Yunus took office on August 8, 2024 \cite{Curtis2025FallHasinaGovernment}. Following the February 2026 parliamentary election, a new Bangladesh Nationalist Party (BNP)-led government took office \cite{IPU2026BangladeshParliamentaryElection}. These political developments provide important context for understanding how the data center was presented and discussed under different administrations. Our study examines how participants understood these changes through their own experiences of living and working around the infrastructure.

\subsection{Participant Recruitment}

We recruited 54 participants through direct field visits, community contacts, and snowball sampling \cite{Goodman1961SnowballSampling}. We sought to include people who had lived or worked in the area for several years and could describe how local conditions had changed. We also sought people whose professional roles gave them knowledge of the data center's operations, local businesses, public services, or community concerns. Our participant pool included local residents, former farmers and fishers, people who had worked during the data center's construction, local business owners and shopkeepers, data center employees and managers, hospital staff, and former Union Parishad representatives. We also interviewed a university faculty member who lived in the area and had knowledge of its environmental conditions. Their different relationships with the land, the local economy, the data center, and nearby resources allowed us to understand the development from multiple perspectives. Participant details are summarized in Table~\ref{Tab:demo}.

\subsection{Field Observations}

We conducted 17 field observation sessions over the four-month study, totaling approximately 55 hours. Our observations took place in neighborhoods surrounding the data center, local markets, nearby roads, residential areas, a local hospital, and areas of ongoing construction. We focused on land use, local businesses, housing, public spaces, environmental conditions, and how residents used these spaces in their everyday lives. During these visits, we took detailed fieldnotes and photographs where appropriate. Figure~\ref{fig:field} shows some of the photographs taken during our fieldwork. Our fieldnotes documented observed activities, conversations, reflections, and questions for subsequent interviews. Since much of the infrastructure development had taken place before our fieldwork, we combined our observations of current conditions with participants' accounts to understand how the area had changed over time.

\subsection{Semi-Structured Interviews}

We conducted 54 semi-structured interviews with participants from the groups described in Section 3.2. All interviews were conducted in Bengali, the native language of the researchers and participants. Each interview lasted approximately 25 to 45 minutes and was arranged according to participants' availability. All the interviews were conducted in person. We used both open-ended and follow-up questions so participants could describe their experiences in their own words. We began by asking participants about their relationship with the area, how long they had lived or worked there, and what they knew about the development of the data center. We then asked about changes they had experienced or observed over time. We adjusted some questions according to participants' roles. For example, we asked data center employees and managers about the facility's development, operation, resource requirements, and changes in management or future plans. We asked local business owners about changes in customers, business activities, and local markets. We asked hospital staff about the health concerns they had observed among patients over the years. We also spoke with former Union Parishad representatives and local community members about the government's development promises, residents' responses to the project, and changes in public discussion following political transitions. Because the data center had been developed over several years, we also asked participants to recall events from different periods. These included the time before the data center was built, the construction period, its later operation, and changes following the transition of government. We used follow-up questions to understand when particular events occurred and how participants connected them to changes in their lives.

\subsection{Data Collection and Analysis}

All interview recordings and notes were transcribed and translated from Bengali into English for analysis. During translation, we focused on preserving the intended meaning of participants' accounts rather than translating each word literally. We referred back to the original Bengali accounts when needed to ensure that the translations reflected participants' experiences accurately. We used an iterative process of open coding and thematic analysis to identify recurring experiences and patterns across the interviews and fieldnotes \cite{BraunClarke2006UsingThematicAnalysis}. We first read the interview transcripts and fieldnotes several times to become familiar with the data. During the initial round of coding, we identified important experiences, activities, and concerns described by participants. The initial codes included changes in land ownership, loss of agricultural work, temporary employment, changing local businesses, rising living costs, groundwater shortages, electricity problems, and changing political narratives. We also coded participants' descriptions of development promises, their reasons for accepting or questioning the project, and their experiences following political change.

We then compared these codes across different participants and grouped related codes into broader themes. For example, codes about land acquisition, employment, local businesses, and household expenses were grouped around changes in local livelihoods and everyday life. Codes related to groundwater, green spaces, electricity, and continuing construction helped us understand environmental and resource-related changes. We also identified a broader theme around the political history of the data center, including the Digital Bangladesh vision, changes in public narratives, and concerns about responsibility after the transition of government.

Through several rounds of review and discussion within the research team, we refined these themes and organized our findings into three main areas. We returned to individual interviews and fieldnotes to examine how different participants understood the same developments. For example, we compared residents' accounts of groundwater shortages with a data center manager's description of the facility's water requirements. We also compared local residents' descriptions of political changes with the experiences shared by data center workers. These comparisons helped us understand differences in perspective and identify questions that could not be answered through interview evidence alone.

\subsection{Positionality and Ethical Considerations}

This study received Institutional Review Board (IRB) approval from the researchers' institution. To protect participants' privacy, we de-identified all participant data by removing names and other identifying information. We were also careful not to disclose details in our findings that could reveal participants' identities.
All researchers are Bangladeshi and familiar with the country's language, culture, and social and political context. This familiarity helped us communicate with participants in Bengali, understand local expressions and community relationships, and ask relevant follow-up questions during interviews. At the same time, we recognized that our positions as university researchers differed from those of many participants, which could influence what participants felt comfortable sharing with us. We also considered how our familiarity with Bangladesh could lead us to make assumptions about participants' experiences. To address these concerns, we paid close attention to participants' own explanations and compared different perspectives during our analysis.

%% file: 5.find.tex
\section{Findings}

\subsection{Changes in Local Livelihoods and Everyday Life}

\subsubsection{Land Acquisition and Expectations of Development}

Eleven participants described how land that was previously used for farming and other agricultural activities gradually came under government control for infrastructure development. Before the acquisition, much of the land was owned by local households who used it for farming, while others worked as sharecroppers (\textit{borga}), growing crops on land owned by others. The acquisition therefore changed not only who owned the land but also how local people could use it to support themselves and their families. P37, who previously farmed their own land, described how these changes affected the area:

\begin{quote}
\textit{``We used to have farmland here. I had my own land where I grew rice and different crops depending on the season. Other farmers also grew rice, vegetables, and whatever crops were suitable for that season. Those who did not own land worked as sharecroppers on other people's land. Many of us used to farm here, but now there are no rice fields left. '' (P37)}
\end{quote}

As the farmland was replaced by buildings and construction, local people could no longer continue the farming activities that had supported them. Participants also explained how promises of local development influenced their decisions to give up their land. As P8 said:

\begin{quote}
\textit{``When they took our land, they talked about Digital Bangladesh. They said our area would develop, there would be more job opportunities and new kinds of work, roads would improve, and schools and colleges would be closer so our children could go to school more easily. Many of us did not want to give up our land at first. But after hearing these promises, we agreed because we thought it would improve our lives'' (P8)}
\end{quote}

The promises of employment, better roads, and improved access to education encouraged some residents to accept the acquisition. Together, these accounts show that land acquisition not only transferred land from local households to the government but also created hope that future development would bring new opportunities and improve people’s lives.

\subsubsection{Changes in Local Livelihoods and Employment}

Eight participants described how their professions and sources of income changed as farming, fishing, and livestock keeping became difficult to continue in the area. Many people who previously depended on these activities had to look for other ways to earn a living. Although the development of the data center created new employment opportunities, most of the jobs available to local people were temporary construction and security jobs. Once construction was completed, many of these opportunities disappeared, while technical and managerial positions remained largely out of reach for local workers. P46 described how people in the area had traditionally earned their living and why they could no longer continue those activities:

\begin{quote}
\textit{``Some of us were farmers and grew rice, while others caught fish and sold them in our local markets.  Others raised chickens, cows, and goats at home. But now those professions are almost gone. There is no farmland left, the river has very little water, and whatever water remains is dirty. There is also not enough space to raise livestock anymore. So now we have to find other kinds of work to survive.'' (P46)}
\end{quote}

For many residents, these activities were their main ways of earning a living. As access to land and other local resources changed, they had fewer opportunities to continue the work they had done for years. The construction of the data center initially provided some alternative employment. However, these jobs did not last. P12 who had worked on the construction project described what happened:

\begin{quote}
\textit{``When the data center was being built, new contract jobs were created. Since our area is quite far from Dhaka, people from outside were hesitant to come here for work. So the government hired local people like us for construction, digging and filling land, building roads, and security work. But when most of the construction was finished, they brought in government employees and removed us. Now we are unemployed because we no longer have our farming work, and the jobs we got during construction are also gone. '' (P12)}
\end{quote}

These temporary jobs provided some income during construction but did not offer a lasting replacement for residents' previous livelihoods. Another participant questioned the kinds of employment opportunities created through the development and who could actually benefit from them:

\begin{quote}
\textit{``They told us that our area would develop, new jobs would be created, and everyone's financial situation would improve. But, most of the positions were technical and managerial, and they went to government engineers and employees. The jobs we received were mostly lower-level work. If we had known this earlier, maybe we would not have agreed to give up our land so easily.'' (P51)}
\end{quote}

Many of the available positions required skills or qualifications that local workers did not have, while the jobs they could access were often temporary. Together, these accounts show how residents moved away from their traditional livelihoods without finding stable employment in the new development.

\subsubsection{Changes in Local Businesses and Community Life}

Four participants described how the types of businesses in the area changed after the development of the data center. Previously, most local shops served farmers and nearby households. Small tea stalls were also common, where residents gathered and spent time together. As farming activities declined and construction increased, new businesses began to appear, including electrical shops, steel shops, and other businesses supplying materials for infrastructure development. 

\begin{quote}
\textit{``We had seed shops, fertilizer and pesticide shops, nurseries, livestock shops, and small tea stalls because most people here were involved in farming. But now, you can see that everything has changed. Electrical shops, steel shops, and other construction-related businesses have grown in the area because the data center needs electrical materials and other supplies.'' (P4)}
\end{quote}

\begin{figure}[t]
    \centering
    \includegraphics[width=\textwidth]{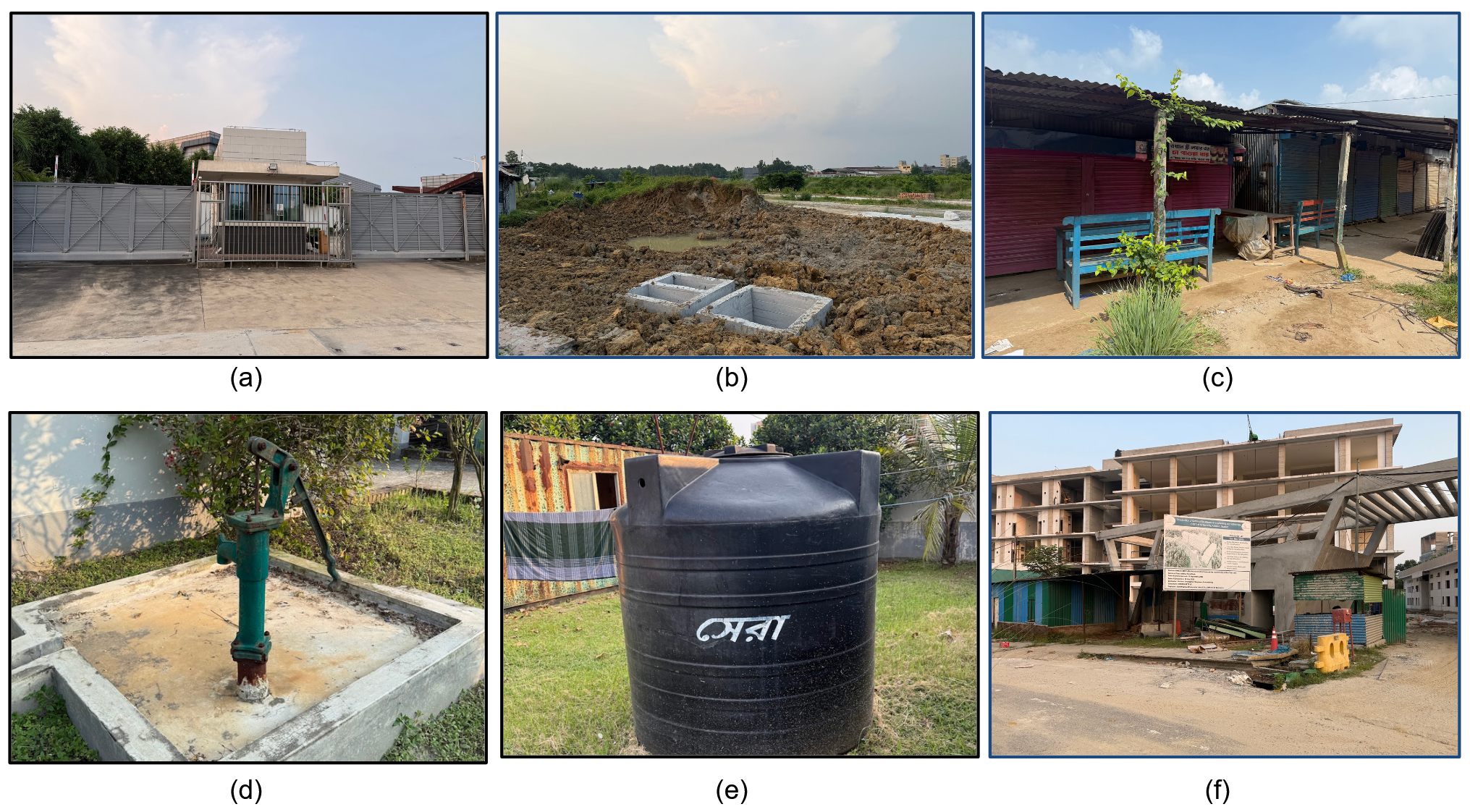}
    \caption{Photographs taken during our fieldwork in Kaliakoir, Bangladesh. (a) The entrance gate of the National Data Center. (b) Land excavated for new construction, illustrating ongoing changes to local land use (Section 4.2.1). (c) Closed tea stalls with empty benches, showing the kinds of social gathering spaces that residents described losing (Section 4.1.3). (d) A traditional tube well, illustrating residents' accounts of difficulties accessing groundwater. (e) A water storage tank of the kind residents now use to store water during shortages (Section 4.2.2). (f) A new building under construction within the Hi-Tech Park, illustrating the continued development that raised concerns among local residents (Section 4.3.4).}
    \Description{Six photographs arranged in two rows. The top row shows the data center entrance, excavated land, and closed tea stalls with empty benches. The bottom row shows a hand-pumped tube well, a black water storage tank, and a multi-storey building under construction with a project signboard.}
    \label{fig:field}
\end{figure}

As fewer people continued farming, shops related to farming were declining, while new shops and businesses emerged to support the data center and construction work. However, these changes also affected places where local people used to meet and spend time together. Another participant P29 described how the area had changed socially:

\begin{quote}
\textit{``Before, our area had a different atmosphere. We had our own local people, shops, and culture. Sometimes we organized small fairs and gatherings. There were many small tea stalls where we would all meet in the evening, sit together, and talk. Our evenings used to feel different. But now many of those tea stalls have closed because local people no longer gather here like they used to.'' (P29)}
\end{quote}

These small shops were not only places for buying and selling goods. They were also part of the community's everyday social life. Figure~\ref{fig:field}(c) shows the kinds of gathering spaces that residents described. As many of these places closed, residents lost some of the familiar spaces where they used to meet. Together, these accounts show how the area's businesses gradually shifted from serving local farming and community needs toward supporting infrastructure development. While new businesses appeared, some of the older shops and gathering places that had been part of local life disappeared.

\subsubsection{Rising Cost of Living}

Eighteen participants described how the cost of living increased as the development of the data center brought new people and businesses into the area. During the planning and construction stages, engineers, contractors, technicians, and other workers began coming from Dhaka and surrounding areas. As more people moved into the area, the demand for housing, food, and other daily necessities increased. These changes created additional financial pressure on residents. P16 described how the arrival of new workers affected the prices of everyday goods:

\begin{quote}
\textit{``When the government started planning the data center, people from Dhaka and other places began coming here. As more people came, the demand for food, groceries, clothes, and other daily necessities increased, but the supply was not enough. Because of this, the prices of many things have increased three to four times compared to before.'' (P16)}
\end{quote}

While the development brought more economic activity into the area, it also made everyday living more expensive for existing residents. The rising cost was not limited to food and other necessities. P43 described how increasing land prices and house rents affected families who had lived in the area for years:

\begin{quote}
\textit{``Land prices have increased a lot since the development started. Because of this, house owners have increased rents by two to three times, and they keep raising them every six months. Many local people who used to live here have already left because they can no longer afford the rent.'' (P43)}
\end{quote}

Together, these accounts show how rising prices and housing costs placed growing financial pressure on local residents. Although the development brought new workers and economic activities into the area, the benefits were not equally available to everyone.

\subsection{Environmental Changes and Access to Essential Resources}

\subsubsection{Removal of Green Spaces}

Seventeen participants described how green spaces in the area were cleared to make room for infrastructure development. Before construction, the area had agricultural fields, forests, wetlands, and other vegetation. Participants explained that one of the first steps in preparing the land for construction was removing these natural areas. Some also raised concerns about how the land was cleared. P11 described how the government prepared the area for construction:

\begin{quote}
\textit{``To clear the greenland the government could have removed the trees and vegetation by cutting them, but to save time, they set fire to those areas instead. After burning the land, they cleared the whole site for construction.'' (P11)}
\end{quote}

The reported use of fire also raised concerns about how the existing environment was treated during this process. We also spoke with a university faculty member who lives in the area and had previously conducted research on its environmental conditions. He explained how removing green spaces affected the area's natural cooling:

\begin{quote}
\textit{``Bangladesh is already a hot country, and without these green spaces, the surrounding area becomes even hotter. As a result, we have to depend more on fans and air conditioners to keep places cool. These cooling systems need more power, which puts additional pressure on our resources.'' (P40)}
\end{quote}

His account shows that losing green spaces also made it harder for residents to cope with rising temperatures. As natural cooling decreases, residents depend more on fans and air conditioners, which adds to the demand for electricity. During our fieldwork, we also observed land being excavated for new construction in the area (Figure~\ref{fig:field}(b)). Beyond the removal of vegetation, these changes also raised concerns about increasing heat and the growing need for resources that local people depend on in their everyday lives.

\subsubsection{Groundwater Use and Local Water Shortages}

Six participants described how access to groundwater has become increasingly difficult for people living near the data center. Groundwater was previously an important source of water for local households, who relied on tube wells for their everyday needs. However, residents reported that water levels had declined and that many households now struggled to get enough water, even after installing deeper tube wells. At the same time, the data center depends on groundwater to cool its equipment and keep its systems running. During our fieldwork, P6 who is a  manager at the data center explained how the facility obtains water for its cooling operations:

\begin{quote}
\textit{``Our data center depends entirely on groundwater for cooling. We have built three water reservoirs, and our water pumps have the capacity to extract around 150,000 to 200,000 liters of water per hour. This water is needed to cool our equipment and keep the data center operating.'' (P6)}
\end{quote}

The manager's account shows that the data center has the capacity to draw a large amount of groundwater for its operations. While the facility relies on groundwater for cooling, residents in the surrounding area described growing difficulties in accessing water for their households. One local resident P48 explained how water availability had changed over the years:

\begin{quote}
\textit{``Before, we could get water from tube wells at around 100 feet deep. But now, even if we go down to 300 feet, we often cannot find water. The Upazila Parishad arranged water tanks for us, but those were not enough for everyone. So now we have to buy water in large tanks using our own money.'' (P48)}
\end{quote}

Households that previously depended on their own tube wells now had to find other ways to obtain water and spend their own money. Figure~\ref{fig:field}(d--e) shows examples of the tube wells and water storage tanks described by residents. P21 also discussed the possibility of greater water demand as the facility expands its computing capacity:

\begin{quote}
\textit{``At present, we are operating with 4 kW servers, but there are plans to introduce 16 kW racks in the future. We think we may need more water when these new systems are introduced.'' (P21)}
\end{quote}

P21's concern about future water demand raises further questions about how groundwater will be shared as the data center expands. Together, these accounts show how the water needs of digital infrastructure and nearby households are becoming an important concern in the area. These experiences show why residents' access to water needs attention alongside the facility's continued operation and future expansion.

\subsubsection{Electricity Disruptions and Rising Bills}

Sixteen participants described how problems with electricity affected their everyday lives after the development of the data center. Households and small businesses in the surrounding area reported frequent power outages and electricity fluctuations. P33 described how electricity availability had changed in their area:

\begin{quote}
\textit{``Our households, local shops, and small businesses have been facing daily power outages. Before the data center was built, we usually had around one hour of power cuts each day. After it was built, the outages increased to eight or nine hours a day. The Upazila Parishad told us that the data center was taking electricity from our local grid to operate and that is why we are facing these difficulties.'' (P33)}
\end{quote}

P33 associated the increase in power outages with the data center's use of the local electricity grid, based on what the Upazila Parishad had told them. While the data center was expected to operate continuously, nearby households and businesses described struggling to maintain their regular activities. Participants also reported higher electricity expenses, although these changes were not experienced equally across nearby areas. P2 described how electricity bills had increased for households connected to the Kaliakoir grid:

\begin{quote}
\textit{``Before, we used to pay around 500 to 600 taka (USD. 4 to 5) a month, but now we have to pay around 3,000 to 4,000 taka (USD. 25 to 35). The data center uses electricity from our Kaliakoir grid. People living in other areas, like Chandra and Bypass, are not facing this issue because they are outside this local grid.'' (P2)}
\end{quote}

P2 associated the increase in electricity bills with the data center's use of the same grid and described how residents in nearby areas outside this grid did not face the same problem. Participants also described how frequent electricity fluctuations affected the household appliances they depended on. As P19 said:

\begin{quote}
\textit{``Because of the frequent electricity fluctuations, our household appliances, like fans, refrigerators, televisions, and water pumps, get damaged much faster than before.'' (P19)}
\end{quote}

Together, these accounts show how residents experienced changes in the availability, reliability, and cost of electricity. Participants associated some of these changes with the data center's use of the local grid, although we did not independently verify these connections.

\subsubsection{Gas Shortages and Growing Dependence on Cylinders}

Twelve participants explained that they started facing gas shortages after the data center was built, which affected their daily household activities. Previously, households had a regular gas supply that they could depend on for cooking. However, participants reported that gas had become increasingly difficult to access, sometimes remaining available for only a short period each day. As P35 said

\begin{quote}
\textit{``Before, we used to have a regular gas supply at home. But after the data center was built, the supply became very limited. Sometimes we get gas for only about 30 minutes a day. Now families like ours have to depend entirely on gas cylinders for cooking and other household needs.'' (P35)}
\end{quote}

Families who previously depended on a regular supply now had to arrange another source of fuel to meet their everyday needs. Although the participant associated this change with the period after the data center was built, the cause of the shortage remains unclear. This account shows how difficulties in accessing basic energy services have become another concern for people living near the new infrastructure.

\subsubsection{Noise, Heat, and Health Concerns}

Seventeen participants raised concerns about nighttime noise, increasing heat, and changes in their health and well-being following the development of the data center. Residents described a continuous humming sound at night that disturbed their sleep. As P19 said:

\begin{quote}
\textit{``At night, we also feel a continuous humming or vibration. When we put our heads on our pillows, we can hear a buzzing sound in our ears. It makes sleeping difficult, and people feel irritated and get headaches because of it.'' (P19)}
\end{quote}

Participants also raised concerns about changes in their health. During our fieldwork, we visited a nearby hospital and spoke with hospital staff who had worked in the area for many years and had seen changes in the health concerns of local patients. They described more people seeking medical help in recent years. One staff member, who had worked at the hospital's front desk for the past 12 years, described what he had observed in the last few years:

\begin{quote}
\textit{``Since the data center started operating, many more people have been coming here to see doctors. Most of them have problems like headaches, coughing, asthma, and difficulty breathing. Before, around eight to ten people would come here each day with these problems. But over the years, the number has kept increasing, and now we see more than a hundred people coming with these problems every day.'' (P54)}
\end{quote}

The staff member described a noticeable increase in people seeking medical care during the years following the data center's development. Although this does not establish what caused these health problems, it shows that people working at the hospital had become concerned about the changes they were seeing among local patients. We also spoke with a doctor, who described how increasing heat was affecting residents' sleep and daily lives:

\begin{quote}
\textit{``The surrounding area has become much hotter than before. Earlier, the nights used to be cooler, and people could sleep comfortably. But now, even at night, the temperature remains high, and many people have difficulty sleeping. This affects their sleep, daily activities, and overall well-being. I regularly see people coming here with these kinds of problems.'' (P25)}
\end{quote}

Together, these accounts highlight residents' and local healthcare workers' concerns about nighttime noise, increasing heat, respiratory problems, headaches, and sleeping difficulties during a period of major changes in the area. Although we did not collect hospital records or medical evidence to establish whether these health problems were caused by the data center, these accounts describe how residents and local healthcare workers experienced and understood changes in the area.

\subsection{Political Changes and Community Accountability}

Participants' accounts covered two political transitions, from the Awami League government to the interim government in August 2024, and subsequently to the BNP-led government in February 2026. We present how these transitions changed political narratives and development priorities surrounding the data center, and how local communities experienced these changes.

\subsubsection{Digital Bangladesh and the Difficulty of Opposing Development}

While promises of local development encouraged some residents to accept land acquisition (Section~4.1.1), others described how difficult it was to oppose the project. Nine participants described how the data center was presented as part of the national Digital Bangladesh vision promoted by the Awami League government. Participants explained that since the data center was associated with the government's vision, opposing it could be seen as standing against the government itself. As P50 said:

\begin{quote}
\textit{``When the government told us they were going to build a data center in our area, they presented it as part of Digital Bangladesh. They said this project would make Bangladesh more modern and powerful and help solve many problems related to technology and government services. But because it was part of Digital Bangladesh, going against the project also meant going against the government. We were worried that we could be punished for opposing it. That is why we did not speak against the project.'' (P50)}
\end{quote}

This quote shows why participants avoided expressing their concerns, even when they were uncertain about how the project might affect their lives. A former Union Parishad representative also described how some local people had concerns about the project from the beginning:

\begin{quote}
\textit{``Local people, who had some education and understood these matters, did not want the data center to be built in our area. We understood that it could bring development, but we also expected that it might create many problems. Now you can see how many different challenges people are facing because of it.'' (P27)}
\end{quote}

His account shows that concerns about the project's possible consequences existed even before its construction. Some residents recognized that the development could bring benefits, but they were also worried about what it might mean for their community. Together, these accounts show that while promises of local development encouraged some residents to agree to the project, its association with the government's national vision made others afraid to express their concerns.

\subsubsection{Changing Political Narratives and Public Perceptions}

Eight participants described how the public image of the data center changed after the transition from the Awami League government to the interim government. Public discussions began to focus more on allegations of corruption, irregularities, and poor management. Participants described how these reports changed the way local people viewed the infrastructure. One local community representative, P9, said:

\begin{quote}
\textit{``We were told that data center would improve our economy and make our area known around the world. But after the government changed, we started hearing negative things about it. Now the government is talking about corruption, irregularities, and problems with how the data center was managed. Many local people no longer see the data center positively because the same project that was presented to us as something very promising is now being described as something very negative.'' (P9)}
\end{quote}

The participant's account shows how changes in government can also change how people understand an existing infrastructure project. The data center itself remained in the same place, but the public messages surrounding it changed. For some residents, however, their views had already begun to change as they experienced problems with their land, livelihoods, and local environment. The new information shared after the political transition gave them further reasons to question the development. As P52 said:

\begin{quote}
\textit{``At first, we thought it would bring good things and help our area develop. But after a few years, we started seeing the problems. Our area changed, and people began facing health problems and many other difficulties. Then the new government came and started talking about corruption and how money had been taken through this project. We had already given up our land and lost our old professions. So now, for people like us, the data center feels more like a curse.'' (P52)}
\end{quote}

This quote shows that the negative view of the data center came from both the problems residents had experienced and the new information being shared after the political transition. Together, these accounts show how the data center's public image changed from a symbol of national development to a project facing allegations of poor management and corruption.

\subsubsection{Cancelled Agreements and Shifting Development Priorities}

Six data center workers described how changes in government affected existing agreements and future development plans related to data center projects. Several agreements and investment plans had previously been made with foreign companies to support data center development in Bangladesh. Participants explained that after the government changed, some of these arrangements were cancelled or did not move forward as originally planned. P31, who is a data center staff, described how the change in government affected earlier agreements:

\begin{quote}
\textit{``After the new government came, many of our previous contracts were cancelled. These included projects involving India's Hiranandani Group, Saudi Arabia's DataVolt, and Yotta. From what we understood, the new government did not want to continue many of the agreements made under the previous government for various political reasons.'' (P31)}
\end{quote}

The participant described how decisions made under one government became uncertain after another government took office. Projects that had already been planned could no longer move forward in the same way, even though the infrastructure and its development needs remained. Another data center staff P3 said

\begin{quote}
\textit{``After cancelling the previous agreements, the government started looking for new companies and making new contracts. But this process takes time. Because of these changes, several data center projects and programs have been delayed. We have also faced major financial losses because of these delays.'' (P3)}
\end{quote}

While the infrastructure remained in place, decisions about its future changed with the government. As a result, projects that were expected to continue faced delays and uncertainty, showing how the development of long-term infrastructure can be affected by changes in government priorities.

\subsubsection{Unresolved Community Concerns and Unclear Responsibility}

Seven participants described concerns about problems that remained unresolved and who was responsible for addressing them. Although the change in government brought allegations of corruption and poor management into public discussion, participants explained that publicly recognizing these problems had not improved their living conditions. As P23 said:

\begin{quote}
\textit{``The new government has now brought these problems to light, but nothing has really been solved. We understand that there were problems with the data center, including corruption and other issues. But what is the solution for us? We are still facing the same problems with our water and land. Nothing has been done to fix these problems for us.'' (P23)}
\end{quote}

For these residents, recognizing problems with earlier development decisions was not the same as addressing their consequences. They continued to face difficulties with land and access to water. The change in public opinion also affected the relationship between data center workers and the surrounding community. A staff member working at the data center described how some residents began to blame workers for decisions made under the previous government:

\begin{quote}
\textit{``After the interim government came, they started publishing white papers about corruption and irregularities related to the data center. Issues including the Oracle deal and the use of Chinese ZTE software, came into public discussion, and people began criticizing the decisions made under the previous government. We were not involved in making those decisions, but local people started looking at us negatively. They began to see the data center in a negative way and sometimes blamed us for these problems. Because of this, there is now some tension between staff like us and the local community.'' (P44)}
\end{quote}

Although the participant said that workers were not involved in the earlier decisions, some residents still held them responsible for the reported problems. This raises questions about who was responsible for addressing residents' concerns after the political transition.

Four participants also described ongoing construction activities in the area. While residents were already experiencing changes to their land, environment, and access to resources, new development projects were still being introduced in the surrounding area (Figure~\ref{fig:field}(f)). Participants expressed concerns that these activities could create further problems for the community. They also described having little information about what was being built or how these projects might affect their lives. As P14 said:

\begin{quote}
\textit{``We have already faced many problems since the data center was built. But even now, we keep seeing new projects starting every so often, and construction work is still going on. We do not really know what else they are building here or what these new projects are for. But we are worried that whatever they build next might bring even more problems for us.'' (P14)}
\end{quote}

Residents were still dealing with the changes they had already experienced, while new construction continued around them. Without knowing what these projects involved, they were unsure how their living conditions might change in the future. Together, these accounts show that despite changes in political narratives and development priorities across the two political transitions, earlier community concerns remained unresolved. 

%% file: 6.discussion.tex
\section{Discussion}

\subsection{The Promise of Digital Development and the Politics of Consent}

Our findings show how the Digital Bangladesh vision shaped both the development of the data center and how local residents responded to it. Jasanoff and Kim's concept of \textit{sociotechnical imaginaries} explains how shared visions of a better future, built around infrastructures, can shape national policies and development decisions \cite{JasanoffKim2015Dreamscapes}. Similarly, Larkin's work on the politics and poetics of infrastructure shows how large infrastructure projects carry promises of modernity and progress beyond their technical functions \cite{Larkin2013PoliticsPoetics}. More recently, Kailash and Lin examined how government and industry actors in Singapore use such visions to present data centers as important assets for national development and economic growth \cite{KailashLin2026LocalizedImaginaries}. Our findings extend this discussion by showing how such visions are experienced by the people living where the infrastructure is built and how they influence decisions about local land and livelihoods.

In Kaliakoir, the Digital Bangladesh vision reached residents through promises of employment, better roads, schools, and improved living conditions. Some residents initially did not want to give up their land but later agreed because they believed the project would improve their lives (see 4.1.1). In his work on the \textit{anti-politics machine}, Ferguson explains how development projects can be presented as solutions to social and economic problems while drawing attention away from the political decisions behind them \cite{Ferguson1990AntiPoliticsMachine}. The government presented the data center as an important step toward Bangladesh's technological progress. However, its development also involved decisions about who would give up their land, whose livelihoods would be affected, and who would benefit from the project which were also political matters. As discussed in Section 4.3.1, some residents feared that opposing the data center would be seen as opposing the government itself and might lead to punishment. Our findings show how the close connection between national development and the ruling government's political vision made it difficult for residents to openly question the project.

Ahmed et al. showed how the Hatirjheel development project in Bangladesh was celebrated as a symbol of modernization, even though it displaced many local residents and disrupted their everyday lives \cite{AhmedMimJackson2015ResidualMobilities}. Our findings build on this work by showing how the political importance of a development project can also make it difficult for residents to express their concerns. This raises an important question about what it means for a community to agree to a development project. In HCI, Im et al. draw on the concept of \textit{affirmative consent} to argue that meaningful consent should be voluntary, informed, specific, and open to reconsideration  \cite{ImEtAl2021AffirmativeConsent}. Drawing on this concept, our findings suggest that community agreement should not be treated as a one-time decision. Residents should have the opportunity to question development decisions and reconsider their support as they experience the actual consequences of a project.

Together, these findings extend HCI discussions of sociotechnical imaginaries and infrastructure politics by showing how national development visions can shape not only how infrastructure is justified but also how local people respond to it. For HCI, this suggests that understanding community participation requires looking beyond whether residents publicly supported or opposed a project. It also requires understanding the expectations and political conditions that shaped their responses. These findings further raise an important question about whether the promised benefits of digital development eventually reached the communities that gave up their resources to support it.

\subsection{The Unequal Consequences of Digital Infrastructure for Livelihoods and Resources}

Our findings show that while the data center was expected to create economic opportunities, its benefits and drawbacks were experienced differently by local residents. Some people gained access to new jobs and business opportunities, while others lost their previous livelihoods and faced higher household expenses. Even among those who found work during construction, some lost their jobs once construction ended. Environmental justice research has long examined how the benefits and burdens of development are distributed across different communities. Schlosberg argues that environmental justice is not only about who experiences environmental harm, but also about whose needs, experiences, and opportunities are recognized in development decisions \cite{Schlosberg2007DefiningEnvironmentalJustice}. More recently, Ngata et al. examined the environmental and socioeconomic effects of data centers on surrounding communities in Northern Virginia \cite{NgataEtAl2025CloudNextDoor}. Our findings build on this research by showing that even people living in the same community can experience infrastructure development differently. In Kaliakoir, many residents who lost their farmland did not have the skills needed for the technical jobs. 

Similar differences appeared in the local economy. New electrical, steel, and construction-related businesses appeared as the area developed. However, many older businesses that served farmers and nearby households declined. At the same time, residents described increasing food prices, house rents, and other living expenses. For example, higher rents could increase the income of property owners, but tenants would have to spend more money on housing. Some residents described having to leave because they could no longer afford to live there. As small tea stalls closed, residents lost familiar places where they used to meet, spend time together, and socialize. 

The unequal costs of development also appeared in residents' access to essential resources. Data centers can require large amounts of water for cooling \cite{Mytton2021DataCentreWaterConsumption}. In our study, a data center manager described the facility's dependence on groundwater, while some residents reported difficulties obtaining water from their tube wells and had to purchase water. Previous HCI research has shown how new infrastructure built on existing infrastructure, much like layers of sediment that accumulate over time \cite{StarRuhleder1996EcologyInfrastructure,WieczorekEtAl2026WhoseTimeCounts}. However, as new infrastructure is added, the needs of the people who already depend on existing infrastructure can be overlooked. Sharma et al. raised similar concerns about how urban planning can overlook local communities' dependence on environmental resources \cite{SharmaMohanKumar2026WhoseDataBuildsCity}. Building on this work, we argue that data center assessments should examine not only how much resources these facilities use but also whether local households can continue to access and afford these resources. 

Understanding environmental consequences also requires examining how residents make sense of changes in their surroundings. Previous research has emphasized that technical measurements alone cannot fully capture what environmental changes mean to local communities \cite{PasekVaughanStarosielski2023WorldWideWebCarbon,Lehuede2025ElementalEthics}. In Kaliakoir, residents relied on explanations from local authorities and comparisons with households outside their electricity grid to understand electricity disruptions and rising bills (Section 4.2.3). They also experienced environmental changes through increasing heat, nighttime noise, and sleeping difficulties (Section 4.2.5). While a local researcher connected the loss of green spaces to increasing heat and resource demands (Section 4.2.1), healthcare workers described growing health concerns among local patients. Other changes, such as gas shortages, remained difficult for residents to explain (Section 4.2.4). Although these accounts do not establish the causes of these problems, they help identify changes that matter to local communities and require further investigation. Building on previous research, we argue that data center assessments should combine technical measurements with residents' experiences and interpretations. This is particularly important when facility-level water consumption data are limited \cite{Mytton2021DataCentreWaterConsumption}.

Together, our findings extend HCI research on data center impacts and environmental justice by showing how changes in livelihoods, living costs, and access to essential resources are connected, and how residents experience and interpret these changes. For HCI, this means that evaluating digital infrastructure requires looking beyond technical performance, investment, and the number of jobs created. It also requires examining whose existing livelihoods are affected, who benefits from new opportunities, and who continues to bear the costs of development over time.

\subsection{Infrastructure Accountability Across Political Transitions}

Our findings show that political leadership can change while the consequences of infrastructure development continue. In Kaliakoir, the government that promoted the data center was no longer in power, but the facility remained operational, and residents continued to face problems associated with its development. Karasti et al. explain that infrastructure needs continued maintenance and support to remain functional over time \cite{KarastiBakerMillerand2010InfrastructureTime}. Similarly, Anand et al. show how infrastructure carries promises of development while its consequences continue to unfold over time \cite{AnandGuptaAppel2018PromiseInfrastructure}. Building on these studies, we argue that long-term responsibility for infrastructure should include not only maintaining the infrastructure itself but also addressing its consequences for local communities. 

Following the two political transitions, the governments responded to earlier data center development decisions in different ways. The interim government published a white paper identifying corruption, irregularities, and administrative weaknesses in earlier ICT development initiatives \cite{BSS2026ICTDivisionWhitePaper}. Data center workers also described how earlier agreements were cancelled and new contracts were sought. However, residents continued to question what had been done to address their problems with land, livelihoods, and access to water. Bovens argues that accountability involves holding decision-makers answerable for their actions \cite{Bovens2007AnalysingAssessingAccountability}.  

Political transitions can also make it difficult to identify who should be held accountable. Nissenbaum's concept of the \textit{problem of many hands} explains how responsibility becomes difficult to determine when many actors are involved in developing and operating technological systems \cite{Nissenbaum1996AccountabilityComputerizedSociety}. In our study, a data center worker described how some residents blamed workers for decisions made under the previous government, even though these workers were not involved in making those decisions. Our findings add a temporal dimension to this problem by showing how responsibility becomes difficult to identify not only across different actors but also across different political administrations. 

Together, our findings extend HCI research on infrastructure accountability by showing why commitments to local communities need to continue beyond the tenure of individual governments. For HCI, this means that infrastructure governance should clearly define which institutions have the authority and responsibility to fulfill development promises and address community concerns.

\begin{figure}[t]
    \centering
    \includegraphics[width=\textwidth]{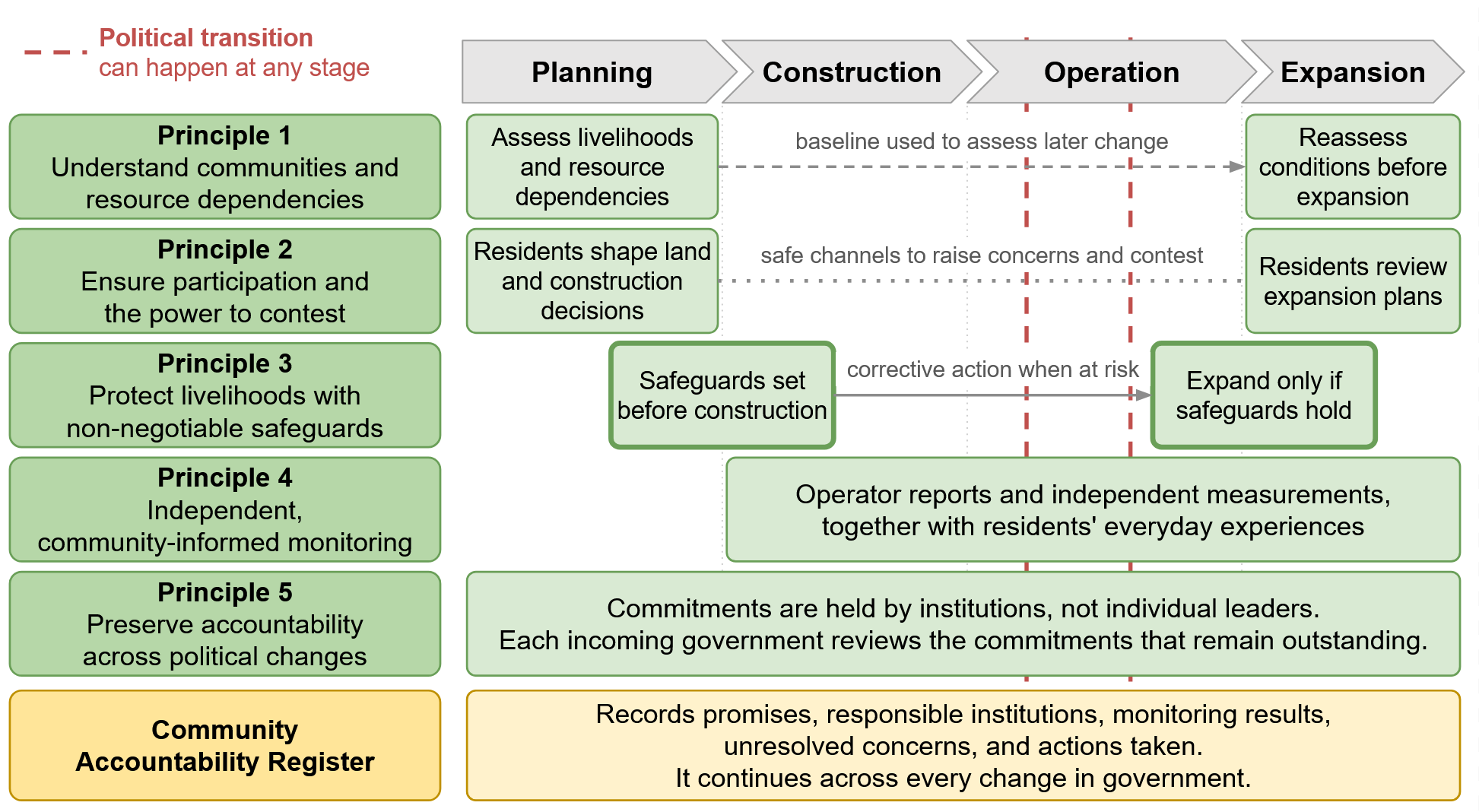}
    \caption{The Community-Accountable Infrastructure Lifecycle Framework. The five principles apply across four stages of infrastructure development: planning, construction, operation, and expansion. Principle 1 establishes a baseline of local livelihoods and resource dependencies to assess later changes. Principle 2 ensures community participation and opportunities to contest decisions throughout the lifecycle. Principle 3 establishes and enforces community safeguards. Principle 4 combines operator reports, independent measurements, and residents' everyday experiences to monitor impacts. Principle 5 maintains institutional responsibility across political transitions, represented by red dashed lines. The Community Accountability Register maintains a shared record of commitments, responsible institutions, monitoring results, unresolved concerns, and corrective actions throughout the lifecycle.}
    \Description{A lifecycle diagram showing five principles across planning, construction, operation, and expansion. Horizontal boxes and connecting lines indicate when activities begin and continue. Red dashed lines represent political transitions that can occur at any stage. A Community Accountability Register spans the entire lifecycle.}
    \label{fig:framework}
\end{figure}

\subsection{Toward a Community-Accountable Infrastructure Lifecycle Framework}

Our findings show that accountability toward local communities should begin before infrastructure construction and continue throughout its lifetime. Sultana and Ahmed's Local-Impact Audit Framework shifts attention from how efficiently a data center uses resources to how its resource use affects the local environment \cite{SultanaAhmed2026BeyondPUE}. The framework emphasizes local environmental conditions, independent verification, and recurring audits. However, our findings show that community accountability involves more than assessing environmental impacts. In Kaliakoir, residents' concerns began with land acquisition and development promises and continued through changes in livelihoods, access to essential resources, and political transitions. Building on our findings and the Local-Impact Audit Framework, we propose a \textbf{Community-Accountable Infrastructure Lifecycle Framework} that examines how communities can influence development decisions, how their livelihoods and resources can be protected, and how institutions can remain accountable to them over time. Our framework comprises five interrelated principles (see Figure~\ref{fig:framework}), described below.

\subsubsection{Principle 1: Understand Local Communities and Resource Dependencies Before Construction}

Our first principle proposes that infrastructure planning should begin by understanding how local communities already use and depend on the area where new infrastructure will be built. As previous research has shown, official records and technical assessments may overlook important relationships between communities and their local resources \cite{StarRuhleder1996EcologyInfrastructure,SharmaMohanKumar2026WhoseDataBuildsCity}. We propose conducting a community and resource dependency assessment before deciding the location and scale of an infrastructure project. This assessment should identify not only landowners but also sharecroppers, renters, local workers, businesses, and others who depend on the area. It should also document existing environmental conditions and the availability and reliability of essential resources, such as water and electricity. Planners should directly engage these groups and combine residents' knowledge with technical measurements. This assessment should inform planning decisions and provide a baseline for examining changes during construction and operation. It should also be updated before major expansions.

\subsubsection{Principle 2: Ensure Meaningful Community Participation and the Power to Contest Decisions}

Our second principle is that communities should have meaningful opportunities to influence development decisions. As discussed in Section 5.1, meaningful community agreement also requires residents to understand what they are agreeing to and feel safe expressing disagreement \cite{ImEtAl2021AffirmativeConsent}. We propose involving different groups of affected residents before decisions about land acquisition, construction, and major expansions are finalized. Communities should have safe and independent ways to raise concerns, question official information, and request a review of decisions \cite{rahman2026bonik}. Authorities should explain why residents' recommendations were accepted or rejected. We also propose establishing a \textbf{Community Accountability Register} to document what was promised to communities, which institutions are responsible, when commitments are expected to be fulfilled, and how progress will be assessed. General political promises should be distinguished from formal commitments and legally enforceable obligations.

\subsubsection{Principle 3: Protect Local Livelihoods and Establish Non-Negotiable Community Safeguards}

Our third principle is that the economic and technological benefits of infrastructure should not be used to justify serious failures to protect local communities. Drawing on environmental justice research \cite{Schlosberg2007DefiningEnvironmentalJustice} and Sultana and Ahmed's principle of compliance gating \cite{SultanaAhmed2026BeyondPUE}, we propose establishing minimum community safeguards before construction begins. These safeguards should include compensation or livelihood support for people who experience development-related losses, including those without formal land ownership. Employment commitments should distinguish between temporary and long-term jobs and consider whether local residents have the skills needed for these positions. Safeguards should also establish requirements for protecting household access to water and electricity, based on local conditions, community needs, and applicable laws. Each safeguard should have clear criteria for assessing whether it is being met and an institution responsible for enforcing it. When these safeguards are at risk or have been violated, responsible institutions should investigate the problems and take corrective action. Construction or expansion plans should be reconsidered if essential community protections cannot be met.

\subsubsection{Principle 4: Establish Independent, Community-Informed, and Continuous Impact Monitoring}

Building on the Local-Impact Audit Framework's emphasis on recurring assessment and independent verification \cite{SultanaAhmed2026BeyondPUE}, our fourth principle proposes continuous monitoring of infrastructure impacts. Such monitoring should combine operator reports and independent measurements with residents' everyday experiences \cite{SharmaMohanKumar2026WhoseDataBuildsCity}. For example, groundwater monitoring should examine the actual water consumption of a data center, changes in local groundwater levels, other sources of water demand, and residents' experiences of water shortages. Monitoring should continue throughout construction, operation, and expansion. It should also assess whether the commitments and safeguards established under Principles 2 and 3 are being met. Assessment results, unresolved concerns, and actions taken should be recorded in the Community Accountability Register and made publicly accessible where appropriate, while protecting residents' privacy and safety. Importantly, the success of corrective actions should be measured by whether they improve residents' conditions, rather than simply whether institutions have responded to their concerns. For example, when measures are introduced to address water shortages, subsequent assessments should examine whether households have regained reliable and affordable access to water. The responsibility for collecting technical evidence and investigating problems should remain with the relevant institutions rather than being placed on local communities.

\subsubsection{Principle 5: Preserve Long-Term Community Accountability Across Political Changes}

Our final principle is that institutional responsibilities toward local communities should continue even when governments, infrastructure operators, or development priorities change. We propose assigning community commitments and unresolved concerns to institutions with the authority and resources to address them, rather than to individual political leaders or infrastructure workers. Where responsibilities are shared across institutions, an authority should be designated to coordinate their actions. These responsibilities should remain documented in the Community Accountability Register throughout the infrastructure's lifetime. When political or institutional leadership changes, incoming authorities should review outstanding commitments, identify who will remain responsible, and publicly explain how these commitments will be addressed. Where applicable, community obligations should also be maintained through contracts, operating agreements, and legal arrangements. Changes to earlier commitments should be documented and explained to affected communities. An ongoing oversight process involving community representatives and responsible institutions should allow residents to seek responses to unresolved concerns across political transitions.

Taken together, our framework provides directions for HCI researchers to design systems and processes that support community participation, independent assessment, and long-term accountability in digital infrastructure development. For policy, it highlights the need for enforceable community safeguards, clear institutional responsibilities, and continuity of community commitments across political changes. The Community Accountability Register connects these activities by maintaining a record of commitments, evidence, institutional responsibilities, and actions over time.

%% file: 6.lim-fw-con.tex
\section{Limitations and Future Work}

This study has several limitations. First, our study focuses on a single state-owned data center in Bangladesh. The experiences of local communities are shaped by the country's social, economic, and political context and may differ in other settings. Our recruitment methods may also have limited the range of experiences represented in our study, particularly those of residents who had already moved away from the area. Fewer women than men participated in our study, which may have limited our understanding of women's experiences. Second, although participants' accounts covered several years of infrastructure development and political change, our fieldwork took place over four months. Our understanding of earlier events therefore relies on participants' memories, and we could not examine how environmental conditions varied across seasons. Third, we did not independently measure the data center's resource consumption or verify the causes of the reported environmental and health problems. Other infrastructure projects and broader changes in the area may also have contributed to these problems. Our study also does not capture the perspectives of all government authorities involved in infrastructure development and local resource management. Finally, we did not apply the scoring methodology of the Local-Impact Audit Framework, and our proposed framework has not yet been implemented or evaluated.

Future work should examine communities surrounding other state-owned and privately operated data centers to understand which experiences are shared across different settings and which are specific to local contexts. Longitudinal studies could follow communities through different stages of infrastructure development and political change. Future research could also combine ethnographic studies with environmental measurements, facility records, and interviews with government authorities and utility providers to better understand the causes of local problems and how institutions respond to them. Finally, future work should implement and evaluate our proposed framework in collaboration with local communities, infrastructure operators, and policymakers, including the design and evaluation of the Community Accountability Register.

\section{Conclusion}

Through a four-month ethnographic study involving 54 participants in Kaliakoir, Bangladesh, we examined how the development of a state-owned data center relates to changes in local livelihoods, environmental conditions, and community experiences across political transitions. We found that promises of local development encouraged some residents to accept the project, while others feared expressing their concerns. Although the development created new economic opportunities, residents also experienced the loss of traditional livelihoods, changes in community life, rising living costs, and difficulties accessing essential resources. We further found that while political transitions changed the narratives and development priorities surrounding the data center, many community concerns remained unresolved. Drawing on our findings and the Local-Impact Audit Framework, we proposed a Community-Accountable Infrastructure Lifecycle Framework to support meaningful community participation, protect local livelihoods and resources, and maintain institutional accountability over time. Together, our contributions shift attention from how digital infrastructure supports national development to how it remains accountable to the communities whose land and resources support its development and operation. Such accountability should continue throughout the life of the infrastructure, even when the governments that promised its benefits are no longer in power.